\documentclass[aps,prl,reprint,amsmath,amssymb,superscriptaddress,longbibliography,floatfix]{revtex4-2}
\usepackage{graphicx}
\usepackage{placeins}
\usepackage{bm}
\usepackage{xcolor}
\usepackage{booktabs}
\usepackage[colorlinks=true,allcolors=blue!55!black]{hyperref}

\newcommand{\gmin}{g_{\min}}
\definecolor{prlblue}{RGB}{0,92,170}
\makeatletter
\renewcommand{\subsection}{\@ifstar\prl@sub\prl@sub}
\newcommand{\prl@sub}[1]{\par\addvspace{0.4\baselineskip}\gdef\prl@title{#1}%
  \global\everypar{\setbox\z@\lastbox\global\everypar{}\textit{\textcolor{prlblue}{\prl@title.}}---}\ignorespaces}
\makeatother
\begin{document}
\title{A few digital gates exponentially improve analog quantum computation for constrained optimization}
\author{Hao Zhang}
\affiliation{Quantum MetaKey Computing Co., Ltd., Shanghai 200030, China}

\author{Fuqiang Guo}
\affiliation{Department of Physics, School of Science and Research Center for Industries of the Future, Westlake University, Hangzhou 310030, China}
\affiliation{Institute of Natural Sciences, Westlake Institute for Advanced Study, Hangzhou 310024, China}
\affiliation{Quantum MetaKey Computing Co., Ltd., Shanghai 200030, China}

\author{Miao Cai}
\affiliation{Quantum MetaKey Computing Co., Ltd., Shanghai 200030, China}

\author{Yanliang Guo}
\email{yanliang.guo@ruc.edu.cn}
\affiliation{Key Laboratory of Quantum State Construction and Manipulation (Ministry of Education), School of Physics, Renmin University of China, Beijing 100872, China}
\affiliation{Quantum MetaKey Computing Co., Ltd., Shanghai 200030, China}

\author{Zheng Yan}
\email{zhengyan@westlake.edu.cn}
\affiliation{Department of Physics, School of Science and Research Center for Industries of the Future, Westlake University, Hangzhou 310030, China}
\affiliation{Institute of Natural Sciences, Westlake Institute for Advanced Study, Hangzhou 310024, China}
\affiliation{Quantum MetaKey Computing Co., Ltd., Shanghai 200030, China}
\begin{abstract}
Local conservation laws divide the configurations of frustrated magnets, gauge theories and constrained optimization problems into topological sectors that no local move connects, and quantum annealing is trapped when the optimum lies in a sector that quantum fluctuations disfavor. 
We insert the logical operators of the constraint, strings that wind around the system, into the sweep as gate layers, and they enlarge the minimum gap by a factor exponential in the
distance around the system. At every size studied, about $10^3$ entangling gates per run reach success probabilities
comparable to or higher than those of the quantum approximate optimization algorithm with the usual single-spin mixer, whose full run takes over $10^{12}$ gates, and annealing alone would likewise need a sweep orders of magnitude longer to match them. The method applies wherever a local constraint separates the optimum from the states that quantum fluctuations favor, as verified in seven combinatorial optimization problems and in simulated Rydberg-atom arrays on a torus and with open boundaries.
Taken together, these results reveal that a few digital gates can exponentially improve analog quantum computation.
\end{abstract}
\maketitle

\begin{figure*}[t!]
\includegraphics{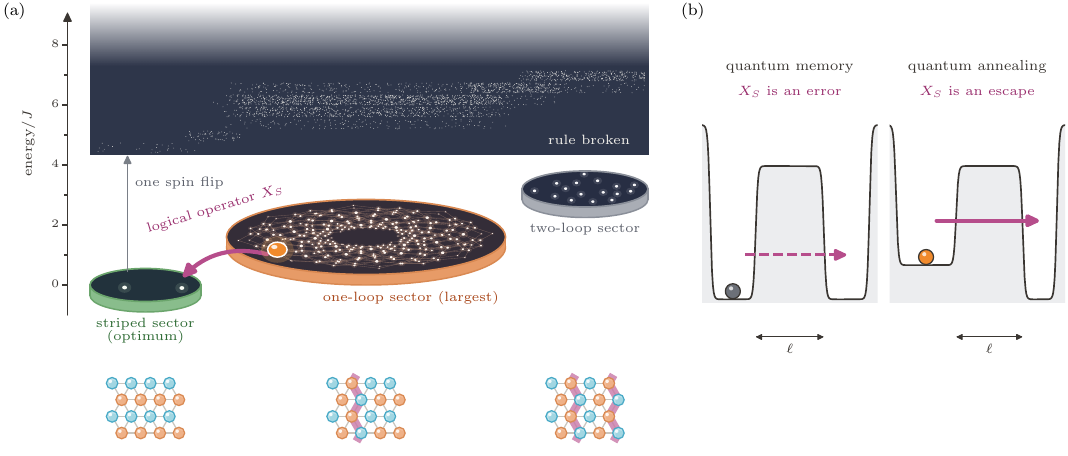}
\caption{\textbf{Logical operators of the constraint let quantum annealing escape topological traps.} (a) Feasible
configurations (points) of a local conservation law on a $4\times4$ triangular lattice wrapped into a torus. Faint lines connect
configurations that differ by one local move, which links configurations only within a topological sector, drawn as a plateau at its energy. Point size grows with the number of available local moves. Configurations that break the triangle rule lie in the upper strip. Below each plateau, a typical configuration shows its flipped loops (shaded). Quantum fluctuations hold the
state (orange ball) in the largest, one-loop sector, while the optimum lies in the striped sector, one logical
operator $X_S$ away. (b) $X_S$ is an error that a quantum memory suppresses and the escape that annealing
needs.}
\label{fig:concept}
\end{figure*}

\subsection*{Introduction}
Quantum annealing now runs on programmable quantum hardware with thousands of superconducting qubits and 
neutral atoms, where it simulates quantum critical and beyond-classical many-body dynamics, probes thermodynamics and
criticality, and approximately solves hard optimization problems with a scaling
advantage~\cite{King2025,Bauza2025,King2023,Vodeb2025,Li2026,Criticality2026,Teza2026,Pelofske2026,Camino2025,GonzalezCuadra2025,Bombieri2025,Semeghini2021,Ebadi2022,Zhang2024cyclic,Zhang2025dc,Zhang2025nn,Johnson2011,Boixo2014,King2018,Harris2018,King2022}.
It prepares ground states of many-body systems and optimization problems by slowly sweeping from a simple initial
Hamiltonian to a target Hamiltonian, succeeding when the sweep time is long compared with the inverse square of the
minimum energy gap~\cite{kadowaki,Finnila1994,Brooke1999,Farhi2000,Farhi2001,Santoro2002,Das2008,albash,Hauke2020,Altshuler2010,Landau1932,Zener1932,Brodoloni2026}. Across frustrated magnets, dimer models~\cite{yan2021qdm,yan2022height,yan2022triangular,feng2026thermal,yan2019sweeping,yan2022sweeping}, lattice gauge
theories~\cite{moessner2000,rokhsar1988,moessner,yan2023,Verresen2021,zhou2025u1rydberg} and constrained optimization tasks such as matching and routing, the target problem is governed by local conservation laws. 
In these problems, strong local constraints restrict the low-energy states to configurations that obey the conservation laws (the feasible configurations), and a weaker cost term selects the optimal configuration among them. Yet these conservation laws also divide the feasible configurations into separate Hilbert subspaces, such as topological \emph{sectors} (Fig.~\ref{fig:concept}a). 
If quantum fluctuations favor one sector while the optimum lies in another, overcoming the topological trap usually requires a global operation on about $\ell$ spins, where $\ell$ is the length of a loop around the system~\cite{laumann2012,Jorg2008,Jorg2010,BapstSemerjian2012,yan2023,zhou2022string}.

Many strategies enlarge or bypass small minimum gaps, from nonstoquastic catalysts and inhomogeneous or biased
driving~\cite{SekiNishimori2012,Albash2019cat,Susa2018,Grass2019} to locally adiabatic and counterdiabatic
schedules~\cite{RolandCerf2002,Demirplak2003,Berry2009,delCampo2013,Sels2017,Zeng2026}, thermal relaxation and
pausing~\cite{Amin2008,Dickson2013,Marshall2019}, error suppression~\cite{Young2013,Matsuura2016}, engineered dissipation~\cite{Mi2024,Zhan2026} and coupling to bosonic modes~\cite{Zhang2026cavity}. Yet remedies built from local terms do not let the sweep escape this topological trap~\cite{laumann2012,ding2024}. Few-qubit catalysts can enlarge a small minimum gap when the crossing occurs between levels in the same sector, where
local paths connect them~\cite{feinstein2022,ghosh2024,feinstein2026}. Yet across different sectors, any local operator still needs a number of steps growing with $\ell$ to flip a loop around the system. What quantum annealing has lacked is a general way to build the nonlocal move connecting sectors
directly from the problem itself.

In a topological quantum memory, this lack of local paths between sectors is an advantage, because local noise can
rarely flip a loop around the system and change the sector unless a logical operator is
applied~\cite{kitaev2003,dennis2002}. In quantum annealing the roles reverse, and the same logical operator becomes the
key to escaping the topological trap (Fig.~\ref{fig:concept}b). We therefore introduce logical-operator quantum
annealing (LOQA), inserting these logical spin-flip strings into the sweep as gate layers.

In the triangular Ising antiferromagnet on a torus, gate layers of vertically winding strings let the sweep escape the trap,
enlarging the minimum gap by a factor that grows exponentially with $\ell$, from about $60$ at $\ell=4$ to about
$8\times10^4$ at $\ell=10$, whereas horizontally winding strings leave it virtually unchanged. With the minimum gap open, the success probability rises by orders of magnitude, well beyond what two-body catalysts or
sweeps slowed at the minimum gap achieve. The same trap appears in a triangular Rydberg-atom array with native van der Waals
interactions~\cite{ebadi2021,scholl2021}, where its minimum gap closes exponentially from $16$ to $40$ atoms and LOQA layers
keep it nearly constant, and logical strings also let the sweep escape the trap in square ice and in dimer grids with holes.

\begin{figure*}[t!]
\includegraphics{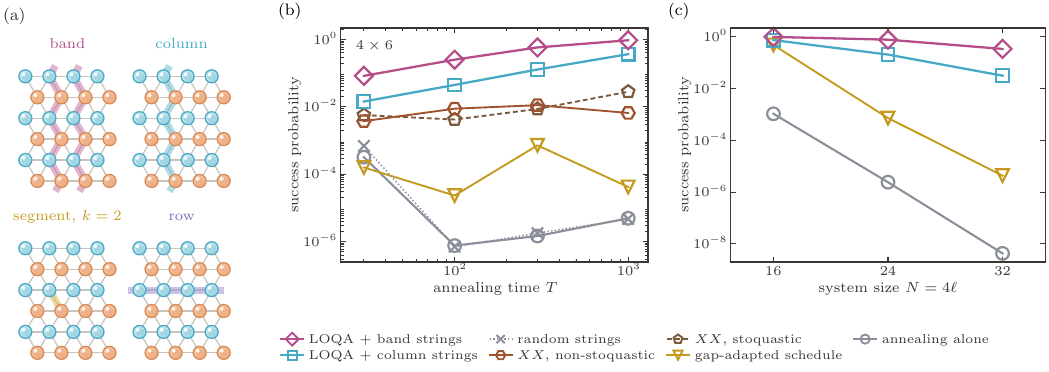}
\caption{\textbf{Logical strings that connect the topological sectors restore the success probability.} (a) String families, each
flipping the shaded spins. A segment covers $k$ spins of a column. (b) Success probability against
annealing time $T$ (in units of $1/J$) on the $4\times6$ torus for LOQA with band or column strings, strings placed at random,
two-body $XX$ catalysts, a schedule slowed at the minimum gap, and annealing alone. (c) Success probability at $T=500$ against the number of spins $N=4\ell$ on $4\times\ell$ tori, where $\ell$ is the
loop length. Logical
strings keep the success probability high as $N$ grows, whereas other methods lose several orders of magnitude.}
\label{fig:strings}
\end{figure*}

\begin{figure*}[t!]
\includegraphics{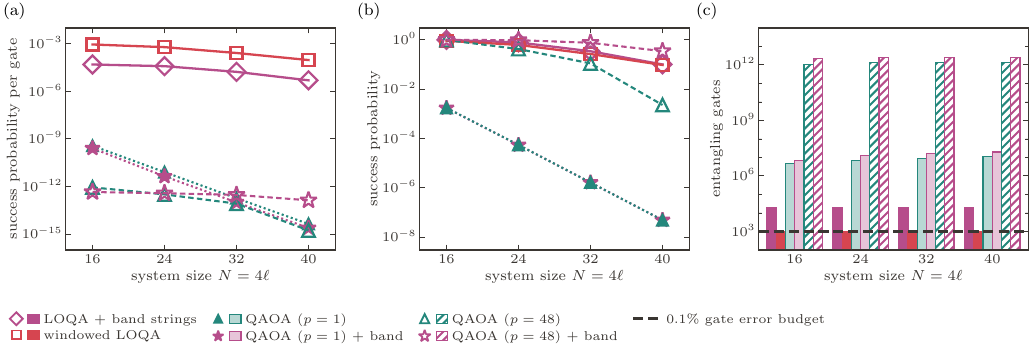}
\caption{\textbf{Logical-operator layers reach a high success probability at a small entangling-gate cost, whereas QAOA
meets the same topological trap.} (a) Success probability per entangling gate against $N=4\ell$, far higher for LOQA. (b) QAOA reaches a high success
probability only with many layers, such as $p=48$, and even then it falls much faster with $N=4\ell$ than LOQA unless
band strings join its mixer. (c) Entangling gates per full run, which for QAOA includes all circuits of its angle optimization, with a fan-out counted as one gate, showing that escaping the trap costs QAOA about nine orders of
magnitude more than windowed LOQA, whose layers confined to a window around the handover need about $10^3$ gates; the dashed line marks the $0.1\%$ gate-error budget, at which gate errors of $10^{-3}$ keep roughly half of the success probability.}
\label{fig:qaoa}
\end{figure*}

\subsection*{Topological trap in quantum annealing}
The trap arises even in the simplest two-dimensional frustrated magnet, the antiferromagnetic Ising model on a
triangular lattice~\cite{yan2023,zhou2022string}. 
Because three spins on a triangle cannot
all be antiparallel, every low-energy state obeys the triangle rule, with one aligned pair per triangle, which on the dual honeycomb lattice is the hard-core dimer constraint with an emergent lattice gauge theory~\cite{moessner} (Sec.~\ref{app:sectors} of the Supplemental Material, hereafter SM). The optimization Hamiltonian is
\begin{equation}
 H_P=\sum_{\langle ij\rangle}J_{ij}\,\sigma^z_i\sigma^z_j ,
 \label{eq:hp}
\end{equation}
on an $L_x\times L_y$ torus, where $\sigma^z_i=\pm1$ is the spin on site $i$ and $\langle ij\rangle$ labels
nearest-neighbor bonds. The coupling $J_{ij}$ equals $J$ on the two diagonal bond directions and a weaker $J_x=0.9J$ on the horizontal bonds, so that an aligned pair, two neighboring spins pointing the same way at
an energy cost $J_{ij}$, costs least on a horizontal bond. This anisotropic setting is intended to lift the degeneracy of the low-lying states of the Hilbert subspaces.
Along a row, a horizontal bond with antiparallel spins marks a place where the row switches between up and down. The triangle rule keeps the number of such switches the same in every row, so they link row by row into vertical defect lines that close around the torus
(Fig.~\ref{fig:concept}a). The number $N_D$ of these lines labels the sectors. Reversing the spins of one closed loop that winds around the torus creates a defect line on each side, so the one-loop sector has $N_D=2$; two separate loops give $N_D=4$, and the striped sector has $N_D=0$, with every row uniform and all aligned pairs on horizontal bonds.
Because aligned pairs cost least on horizontal bonds, the
optimum, the ground state of $H_P$, lies in the striped sector, yet the one-loop sector holds over a hundred times as many states,
$296$ against $2$ on the $4\times4$ torus, where the two striped states are both optimal. Removing a pair of defect lines requires
flipping spins across the full height, minimally one column of length $\ell=L_y$.

The sweep enters the one-loop sector, whose classical energy is higher than that of the striped sector, because quantum fluctuations favor the sector in which the state can spread most widely. The anneal interpolates linearly from the transverse-field Hamiltonian $-\Gamma\sum_iX_i$ to $H_P$,
\begin{equation}
 H(s)=-\Gamma(1-s)\sum_iX_i+sH_P ,
 \label{eq:anneal}
\end{equation}
where $X_i$ flips spin $i$, $\Gamma=2J$ is the transverse-field strength, and $s=t/T$ is the progress at time $t$ of an
anneal of duration $T$. It starts from an equal superposition of all spin
configurations. As $s$ grows, $H_P$ penalizes configurations that break the triangle rule, and the state concentrates
on feasible ones. Once the transverse-field term is weak compared with this penalty, it can move the state only between
feasible configurations, through local moves, the single-spin flips that keep the triangle rule. To lowest order in
$\Gamma$ the state therefore spreads within each sector but cannot pass from one sector to another. Within a sector
all configurations share one classical energy $E^{\rm cl}_{N_D}$, so the transverse-field term can lower the energy only by spreading the state
over them as a superposition. Like a particle hopping on a lattice, the state lowers its energy more the more local moves
link each configuration to others, the mechanism behind order by disorder in frustrated transverse-field Ising
models~\cite{moessner2000,moessner,king2021}. On four-column tori, the striped and two-loop sectors have no local moves, however many
configurations they hold, and gain nothing, whereas the configurations of the one-loop sector are linked by many
local moves. Quantitatively, we project $H(s)$ onto the feasible configurations and treat the transverse-field term to first order in
$\Gamma$, which gives the lowest level of each sector $N_D$ approximately as
\begin{equation}
 E_{N_D}(s)=-\Gamma(1-s)\lambda_{N_D}+sE^{\rm cl}_{N_D} ,
 \label{eq:eff}
\end{equation}
where $\lambda_{N_D}$ is the largest eigenvalue of $P_{N_D}\sum_iX_iP_{N_D}$, the transverse-field operator
restricted by the projector $P_{N_D}$ onto the feasible configurations of the sector. Because the transverse-field term enters with a minus sign, the lowest level of the sector takes the largest eigenvalue $\lambda_{N_D}$. Because this operator links each configuration of the sector to those one local move away, $\lambda_{N_D}$ lies between
the average and the largest number of local moves per configuration. In other words, it is a measure of how many local moves are available to a typical configuration. Quantum fluctuations therefore hold the system
in the one-loop sector until a late handover $s_c$, where the lower classical energy of the striped sector, whose
aligned pairs all sit on the weaker horizontal bonds, overtakes the energy that the one-loop sector gains from spreading.

\begin{figure*}[t!]
\includegraphics{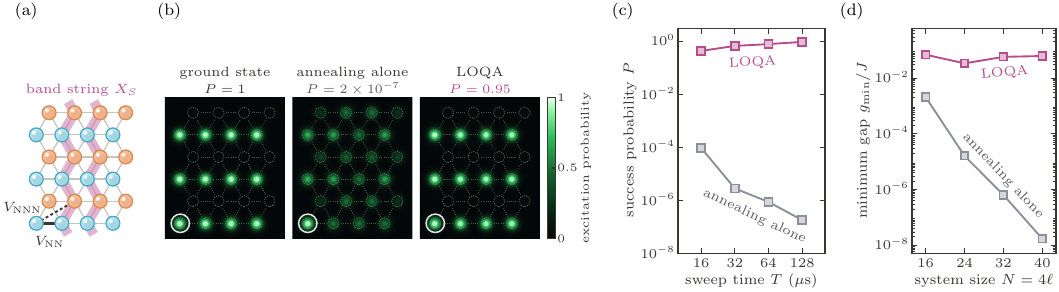}
\caption{\textbf{The same topological trap occurs in a triangular Rydberg-atom array, and LOQA lets the sweep escape it.} (a) $4\times6$
triangular array on a torus, in the striped ground state with van der Waals couplings $V_{\rm NN}$
and $V_{\rm NNN}$ and a band string $X_S$ (shaded). (b) Conditional Rydberg excitation probability given the ringed atom is excited, for
the ground state, annealing alone and LOQA at $T=128\,\mu$s ($P$, striped probability). Annealing alone ends with two defect lines. (c) Success probability $P$ against sweep time $T$, which falls with slower sweeps for annealing alone and rises for
LOQA. (d) Minimum gap $\gmin$ against the number of atoms $N=4\ell$, which closes exponentially for annealing alone
and stays nearly constant with LOQA.}
\label{fig:rydberg}
\end{figure*}

At first order the lowest one-loop and striped levels simply cross at $s_c$, because local moves do not connect the two
sectors. The minimum gap at this crossing therefore requires a sequence of $\ell$ consecutive spin flips, one for each spin of a column,
which removes a pair of defect lines while every intermediate state breaks the triangle rule
(Fig.~\ref{fig:concept}a). Each flip contributes a factor of $\Gamma$ over the energy cost of breaking the triangle rule, so the coupling
appears only at order $\ell$ in $\Gamma$ and the minimum gap shrinks exponentially with $\ell$, like the
tunnel splitting between sectors of a topological memory~\cite{kitaev2003}. Exact diagonalization and
density-matrix renormalization group (DMRG) calculations confirm this decay for the minimum gap $\gmin$ between the two
lowest levels that the sweep can reach (SM, Sec.~\ref{app:methods}), $\gmin\propto e^{-r\ell}$ with decay rate $r=1.43$ (Fig.~\ref{fig:gap}b). Because widening the torus at fixed $\ell$ does
not lengthen the path between sectors and keeps a far larger minimum gap than a longer torus with the same number of
spins (about seven times larger on the $6\times4$ than on the $4\times6$ torus), loop length, not system
size, sets the trap, leaving standard annealing stuck in the
one-loop sector even for very slow sweeps (Fig.~\ref{fig:strings}b).

\subsection*{Escape from the trap}

A single operation that flips a whole column at once removes two adjacent defect lines in one step and
turns such a one-loop configuration into the stripes (Fig.~\ref{fig:concept}a), coupling the two sectors at an order
that no longer grows with $\ell$. This operation is $X_S=\prod_{i\in S}X_i$, which flips every spin of a loop $S$ around the torus. We call such an
operator, which connects two topological sectors, a logical operator of the constraint
(Fig.~\ref{fig:concept}). Any
strip that winds once around the torus vertically gives such a logical operator, a logical string that creates or removes
two defect lines along its edges. LOQA adds these logical operators to the anneal as gate layers $\exp(i\theta X_S)$, inserted one at a time at intervals during the sweep, with an angle $\theta$ that rises and then falls (SM, Sec.~\ref{app:methods}). Each layer is a unitary gate. It can be compiled in two ways: as an ancilla parity check in which the final measurement is replaced by a rotation, which uses two multi-qubit fan-out gates per string for any $\ell$, or as nearest-neighbor two-qubit gates whose number grows with $\ell$ (SM, Sec.~\ref{app:implement}). Closely spaced layers act on average as a term proportional to $-\sum_SX_S$ added to $H(s)$, and the minimum gap with strings is the gap of this combined Hamiltonian.

Which logical strings to use still matters, because a string acting on the striped optimum produces a single one-loop
configuration and couples the optimum to the one-loop ground state only through the amplitude of that configuration.
Column strings flip one column and create two adjacent defect lines, whereas band strings flip $L_x/2$ adjacent columns
and place the two lines half the system apart (Fig.~\ref{fig:strings}a). A local move shifts a defect line sideways by one site in one row, so two lines that sit side by side block each other, whereas lines half the torus apart move independently. Since the one-loop ground state weighs most heavily the configurations with the most local moves, band strings couple to it most strongly. With either family the state follows the adiabatic path into the
striped optimum (Fig.~\ref{fig:strings}b), and the strings enlarge the minimum gap by a factor that grows exponentially with $\ell$, with the decay rate $r$ of the minimum gap falling from
$1.43$ for annealing alone to $0.39$ with column strings and $0.22$ with band strings, so that at $\ell=12$ band
strings make the minimum gap about $8\times10^5$ times larger (Fig.~\ref{fig:gap}b).

\subsection*{Success probability and cost}

A larger minimum gap means a higher success probability $P$, the probability of finding the final state in a ground
state of $H_P$, and band strings bring $P$ close to one (Fig.~\ref{fig:strings}b). Annealing alone, strings of the same
size placed at random and a two-body catalyst $\pm\sum_{\langle ij\rangle}X_iX_j$ stay far lower, because only logical
strings connect the sectors in a single step, whereas the catalyst couples them only at order $\ell/2$. A schedule
slowed where the exact gap is small adds nothing that couples the sectors either, so on the $4\times6$ torus it stays
far below band strings (Fig.~\ref{fig:strings}b). As the torus grows, the success probability without logical strings
drops by orders of magnitude (Fig.~\ref{fig:strings}c).

The quantum approximate optimization algorithm (QAOA) with a single-spin mixer, which flips one spin at a time, meets the same trap, and even with many
layers its success probability falls by orders of magnitude as the torus grows, unless band strings join the mixer
(Fig.~\ref{fig:qaoa}b). Logical strings thus repair a digital algorithm as well. LOQA
needs far fewer entangling gates, because the anneal runs as a native analog sweep and only the strings need them: with
layers confined to a window around the handover, a run takes about $10^3$ gates, counting each multi-qubit fan-out as one gate, against over $10^{12}$ when every circuit used to optimize $48$ QAOA
layers is counted, so LOQA reaches a far higher success probability per entangling gate (Fig.~\ref{fig:qaoa}a,c).

\subsection*{The trap in a Rydberg-atom array}

The trap also forms in a neutral-atom array without engineered couplings, where atoms on a triangular lattice are driven
between their ground and Rydberg states at Rabi frequency $\Omega$ and detuning $\Delta$, repelling via the van der
Waals interaction $V_{ij}=C_6/r_{ij}^6$ at distance $r_{ij}$~\cite{ebadi2021,scholl2021,yan2023kagome},
\begin{equation}
 H=\frac{\Omega}{2}\sum_iX_i-\Delta\sum_in_i+\sum_{i<j}V_{ij}\,n_in_j ,
 \label{eq:ryd}
\end{equation}
where $n_i\in\{0,1\}$ counts the Rydberg excitation on atom $i$ and $X_i$ flips it (Fig.~\ref{fig:rydberg}a). At the end of the sweep the array realizes a triangular Ising antiferromagnet with equal nearest-neighbor couplings in all three directions. The weaker repulsion between farther atoms acts like an effective anisotropy $J_x<J$ in Eq.~\eqref{eq:hp} and selects the horizontal stripes on these tori.
Swept this way over times up to $128\,\mu$s, far shorter than the inverse minimum gap on the larger tori, the array performs worse the slower it runs, because slower ramps hold it more adiabatically in the one-loop sector with two defect lines
(Fig.~\ref{fig:rydberg}b), so that on a $24$-atom torus the slowest sweep reaches the striped ground state with
probability only $2\times10^{-7}$ (Fig.~\ref{fig:rydberg}c). Without strings the minimum gap closes exponentially with
the number of atoms, whereas band-string layers during the final ramp keep it nearly constant (Fig.~\ref{fig:rydberg}d)
and let the array track the adiabatic path into the striped ground state with probability $0.95$ on $24$ atoms, a probability that slower sweeps now raise instead of lower (Fig.~\ref{fig:rydberg}c).

\subsection*{Discussion}

The trap is set by the topology of the constraint rather than by the energy landscape of a particular instance. Local
conservation laws split the configurations into sectors that only a loop around the system connects, and when
fluctuations favor one sector while the optimum lies in another, the minimum gap closes exponentially with the length
of that loop. The same topology also provides the escape, because the logical operators of the constraint connect the sectors in a single step and follow from the constraint graph alone. Any two feasible configurations differ
by closed loops of changed variables. Local moves can deform away a loop that does not enclose a hole or wind around the system, but not one that does; grouping the loops that local moves turn into one another defines the
\emph{sector group}. Loops that local moves contract to a point act trivially, and the generators are the loops that cannot be deformed away, which give the logical operators
(SM, Sec.~\ref{app:general}). A repair
that appeared to require knowing the solution~\cite{laumann2012} thus needs only the structure of the constraint, and
logical operators of the constraint likewise raise the success probability of annealing in problems as diverse as
freight scheduling, chemistry and radio-frequency planning (End Matter). The string
layers share their multi-qubit form with logical-$X$ mixers and constraint-preserving
drivers~\cite{zhang2021qed,hen2016cqa,hen2016drivers,hadfield,leipold2021,leipold2024,fuchs2024}, but LOQA applies
them as gate layers within full-space analog annealing, without encoding a subspace. Real arrays and practical optimization problems, whose constraint graphs are drawn on a finite region, have open
boundaries, and there we still expect an approximate topological trap. A defect line can then leave through an edge, but only after crossing the whole system through a long chain of local
moves. In Rydberg arrays with open boundaries, the minimum gap indeed still closes rapidly with the number of
atoms (SM, Sec.~\ref{app:open}). Band strings that run from boundary to boundary still restore the success probability there, so both the trap and its escape
through logical operators can be tested in realistic Rydberg-array experiments.

\section*{Acknowledgments}
We thank Xue-Feng Zhang for helpful discussions. The work is supported by the Scientific Research Project (Grant No. WU2025B011), Feng-Ying Career Development Chair Fund and start-up funding of Westlake University, and the Natural Science Foundation of China (Grant No. 12674188).  
The authors thank the IT office and the HPC center of Westlake University for providing HPC resources and help. 

\section*{Data availability}
The data that support the findings of this article are available from the authors upon request.

\bibliography{refs}

\section*{End Matter}
\subsection*{Generality of LOQA}
\begin{figure*}[p]
\centering
\includegraphics[width=\textwidth]{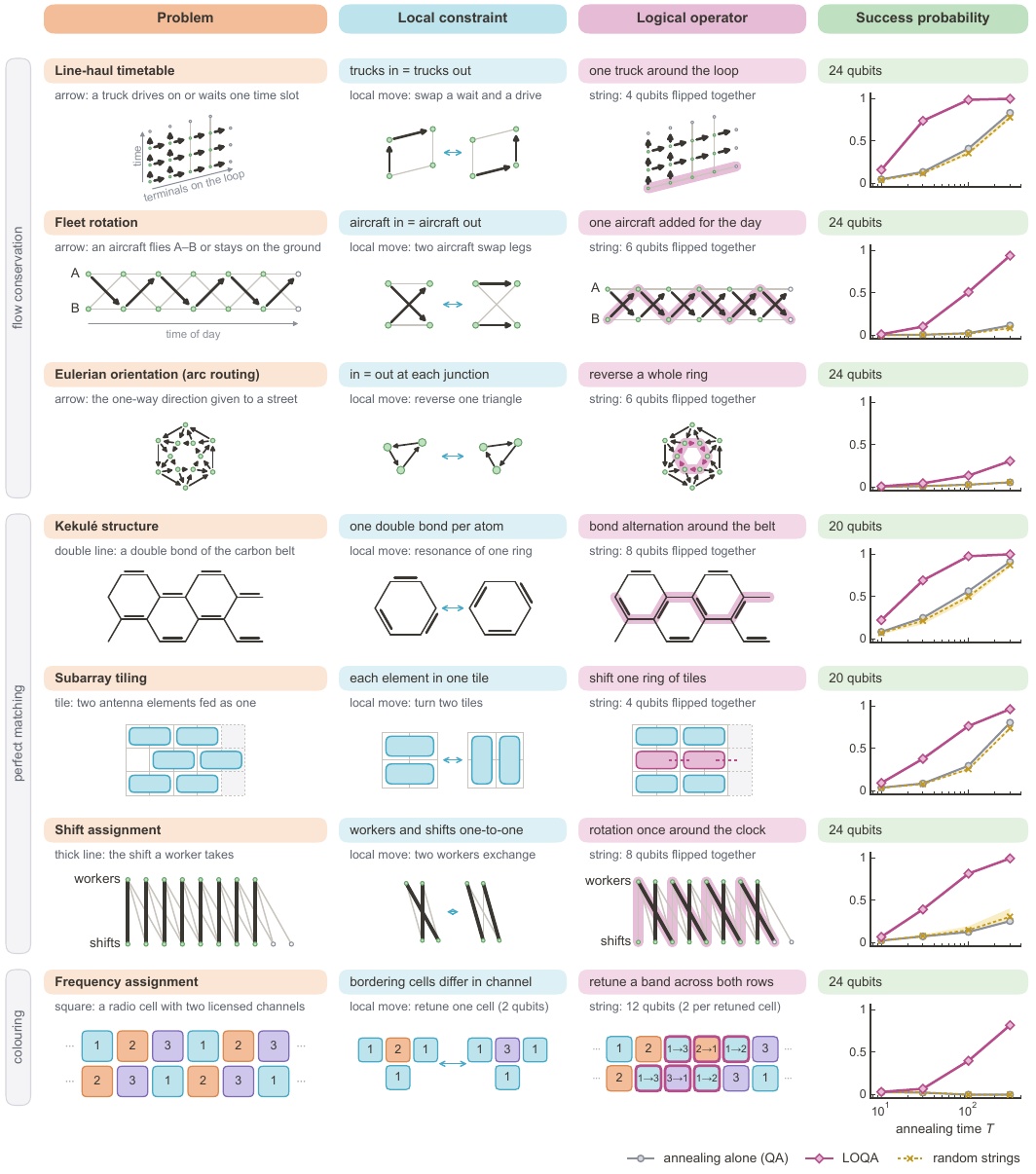}
\caption{\textbf{Logical operators of the constraint raise the success probability of annealing in seven optimization
problems with flow-conservation, perfect-matching and coloring constraints.} Three problems conserve a flow (trucks of a
line-haul timetable, aircraft of a fleet rotation, streets of a network oriented at minimum cost). Three are perfect
matchings (double bonds of a carbon belt, two-element subarrays tiling an antenna array, workers paired with shifts).
The seventh is a coloring (radio channels assigned to twelve cells in two rows closed into a ring, where each cell may
use two of three channels and bordering cells must differ).}
\label{fig:universality}
\end{figure*}

The topological trap is not special to the triangular Ising model and appears in optimization problems from many
fields whose hard constraints are local conservation laws or local rules. Figure~\ref{fig:universality} shows seven of
them, from freight timetabling, airline fleet planning, street routing, chemistry, antenna design, workforce scheduling
and radio-frequency planning, built on three kinds of constraint, flow conservation, perfect matching and coloring.
Annealed with the protocol of the main text and layers of the logical operators of each constraint, LOQA reaches a far
higher success probability than annealing alone and than random strings of the same lengths in every one of them, most
clearly at intermediate annealing times. More details are given in SM, Sec.~\ref{app:general}.

\onecolumngrid
\clearpage
\begin{center}\textbf{\large Supplemental Material}\end{center}
\linespread{1.1}\selectfont%
\setcounter{secnumdepth}{1}%
\setcounter{section}{0}\setcounter{figure}{0}\setcounter{equation}{0}\setcounter{table}{0}
\renewcommand{\thesection}{S\arabic{section}}
\renewcommand{\thefigure}{S\arabic{figure}}
\renewcommand{\theequation}{S\arabic{equation}}
\renewcommand{\thetable}{S\arabic{table}}

\section{Local constraint, dimer covering and topological sectors}
\label{app:sectors}
This section explains how the triangle rule of the triangular Ising antiferromagnet, Eq.~\eqref{eq:hp}, becomes a
conservation law, and why that law divides the feasible configurations into sectors that no local move connects. The
construction follows Refs.~\cite{moessner2000,moessner,yan2023}.

\begin{figure}[!htb]
\centering
\includegraphics{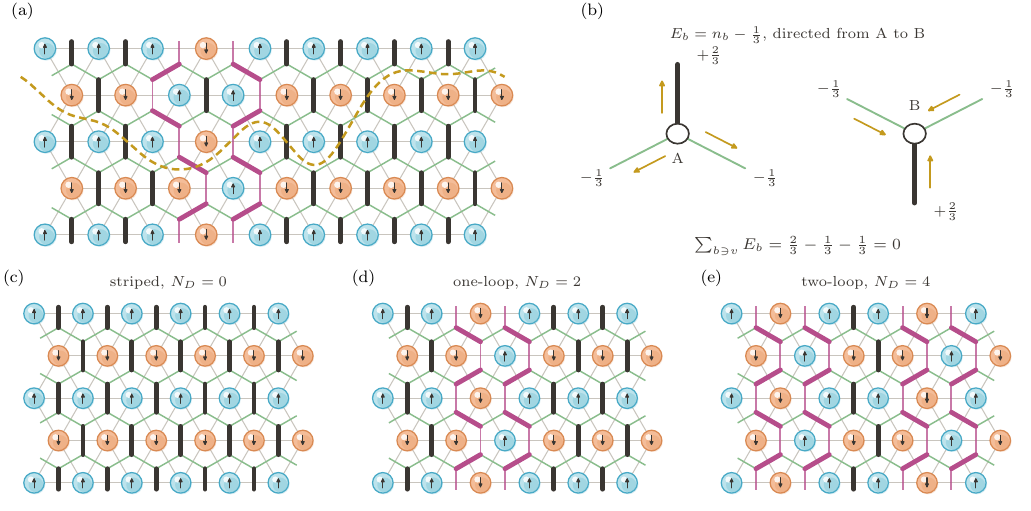}
\caption{\textbf{From the triangle rule to topological sectors.} \textbf{a}, A feasible configuration (blue, spin up;
orange, spin down) on the triangular lattice (grey lines), with the dual honeycomb lattice in green. Every triangle holds one aligned pair, and a dimer (thick line) sits on the bond of the dual honeycomb
lattice that crosses it. Dimers on the honeycomb bonds that cross horizontal bonds are dark, dimers on those that cross tilted bonds are magenta, and the dashed
line is a cut $C$, a closed line that winds around the torus. \textbf{b}, The field $E_b=n_b-1/3$, directed from sublattice A to sublattice B, sums to zero at
every honeycomb site. \textbf{c}--\textbf{e}, Striped, one-loop and two-loop configurations. Each defect line (magenta)
alternates between tilted dimers (thick) and vertical bonds without a dimer (thin) and runs through the full height.}
\label{fig:dimer}
\end{figure}

\emph{Dimer covering.} An antiferromagnetic bond has its lowest energy when its two spins are antiparallel, but the three
spins of a triangle cannot all be antiparallel to one another, because once two of them point in opposite directions, the
third is parallel to one of the two. Every triangle therefore contains either one aligned pair (two spins up and one
down, or the reverse) or three (all spins parallel). Because each aligned pair costs energy, the system lowers its
energy by keeping the number of aligned pairs as small as possible, which means exactly one in every triangle. This
condition is the triangle rule, and the configurations that satisfy it are the feasible configurations.

To write this rule in terms of dimers, we place a site at the center of every triangle and connect the centers of any two
triangles that share a bond. These sites form the dual honeycomb lattice, and each honeycomb bond crosses exactly one bond
of the triangular lattice. Wherever the two spins on the crossed bond are aligned, we put a dimer on the honeycomb bond,
drawn as a thick line in Fig.~\ref{fig:dimer}a. The three honeycomb bonds that meet at a site cross the three bonds of the surrounding triangle,
so one aligned pair in every triangle means exactly one dimer at every honeycomb site, which is the hard-core dimer
constraint~\cite{moessner}. Reversing all spins keeps every aligned pair in place, so each dimer covering obtained in this
way corresponds to two spin configurations.

\emph{Gauss law.} The honeycomb lattice is bipartite, with its sublattices A and B at the centers of the triangles of
the two orientations. Let $n_b=1$ if honeycomb bond $b$ carries a dimer and $n_b=0$ otherwise, and define on each bond the
field $E_b=n_b-1/3$, directed from its A end to its B end. Each site $v$ has three bonds, one of them with a dimer, so
that
\begin{equation}
 \sum_{b\ni v}E_b=\frac23-\frac13-\frac13=0
 \label{eq:gauss}
\end{equation}
at every site (Fig.~\ref{fig:dimer}b). This is the Gauss law of a lattice gauge theory without charges, in which the field
has no sources and the triangle rule is the gauge constraint.

\emph{Conserved flux.} We now cut the torus along a closed line $C$ that winds around it, such as the dashed line in
Fig.~\ref{fig:dimer}a, and add up the field on all honeycomb bonds that the line crosses. This sum is the flux through
the cut,
\begin{equation}
 \Phi_C=\sum_{b\in C}\pm E_b ,
 \label{eq:fluxdef}
\end{equation}
where the sign records the direction of the crossing. Following the line around the torus (left to right in
Fig.~\ref{fig:dimer}a), we take the plus sign if the bond, directed from A to B, crosses from the right-hand to the
left-hand side of the line, and the minus sign otherwise. Where the line bends back and crosses the same bond again, the
signs alternate and the extra crossings cancel.

The flux does not change when we move the line. As long as the line does not pass over a honeycomb site, it crosses the
same bonds and the sum stays the same. When the line passes over a site, the bonds that it crosses change. Let the three bonds
of the site carry the fields $E_1$, $E_2$ and $E_3$, and let the line cross bond 1 before the move and bonds 2 and 3 after
it. Bond 1 lies on one side of the site and bonds 2 and 3 on the other, so they enter the flux with opposite signs, and
the contribution of the site changes from $\pm E_1$ to $\mp(E_2+E_3)$. These two are equal because $E_1+E_2+E_3=0$
[Eq.~\eqref{eq:gauss}], so the sum again stays the same.

The flux does not change under a local rearrangement of the dimers either. If the dimers change only inside a region
that does not wind around the torus, we can move the line out of that region, where it crosses only bonds whose
dimers have not changed, so the flux is the same before and after the rearrangement.

The conserved flux sorts the feasible configurations into classes. As long as every step keeps the
triangle rule, no sequence of local rearrangements turns a configuration into one with a different flux. The space of
feasible configurations is therefore split into separate classes, which are the topological sectors of the main text.
To see what distinguishes the sectors in terms of the spins, we calculate the flux $\Phi_y$ through the simplest line, a
straight one along row $y$ of the triangular lattice. This line crosses the $L_x$ honeycomb bonds dual to the horizontal bonds of that
row, which all point upward from A to B and therefore all enter with the plus sign. The row has $L_x$ pairs of
neighboring spins. There is one dimer for each pair whose two spins are aligned, and no dimer for each pair whose two
spins are antiparallel. The antiparallel pairs are the switches of the main text, and their number is $N_D$, so the line
crosses $L_x-N_D$ dimers in total. The flux $\Phi_y$, the sum of the field $E_b=n_b-1/3$ over these $L_x$ bonds, is
therefore
\begin{equation}
 \Phi_y=\sum_{b\in y}\Big(n_b-\frac13\Big)=(L_x-N_D)-\frac{L_x}{3}=\frac{2L_x}{3}-N_D .
 \label{eq:flux}
\end{equation}
We therefore label the sectors by the number of switches $N_D$, which is the same in every row because the flux does not change
when the line moves from one row to the next. This number is always even. If we start at one spin and walk along the row,
the spin direction reverses at every switch, and after $L_x$ steps the periodic boundary brings us back to the spin where
we started. The direction must then be the original one, which requires an even number of reversals, so the sectors have
$N_D=0,2,4$ and so on. We do not consider the flux in the other direction, because $N_D$ alone fixes the classical energy,
$E^{\rm cl}_{N_D}=-(2J-J_x)L_xL_y+2(J-J_x)N_DL_y$, which is lowest at $N_D=0$, where every aligned pair lies on a horizontal bond and costs least. The $N_D$ defect lines of
the main text are the magenta lines in Fig.~\ref{fig:dimer}d,e. Each of them alternates between two kinds of honeycomb
bonds, a vertical bond without a dimer (thin), which marks the switch in one row, and a tilted bond with a dimer (thick),
which connects this switch to the one in the next row.

The names of the sectors count the loops of reversed spins. Starting from a striped configuration, we reverse the spins
along one closed loop that winds vertically around the torus, such as the column in Fig.~\ref{fig:dimer}d. Every row then
switches once where it enters the loop and once where it leaves it, so the loop is bounded by two domain walls, one on
each side. These domain walls are two defect lines, and the configuration belongs to the one-loop sector with $N_D=2$. Two
separate loops give four defect lines in the same way, which is the two-loop sector with $N_D=4$
(Fig.~\ref{fig:dimer}e).

\emph{Local moves.} To reach the striped optimum from the one-loop sector, the anneal must remove a pair of defect lines.
The transverse field flips single spins, and a flip that keeps the triangle rule only moves a switch from one side of the
spin to the other. It shifts the defect line sideways by one site in that row but never removes it, so
no sequence of local moves leads from one sector to another. When the transverse field is weak compared with $J$, these local moves are its only effect at lowest order, so the state
stays trapped in the sector that it entered. To leave this sector, the field must flip at least a full column one spin at
a time, passing through configurations that break the triangle rule and thus violate Eq.~\eqref{eq:gauss}. A logical
string flips the whole column in a single step, and this is the move that LOQA adds to the sweep.

\section{Minimum gap of the string families}
\label{app:gap}

The minimum gap $\gmin$ is the smallest energy separation, over the whole sweep, between the instantaneous ground
level and the first excited level that the sweep can reach. The sweep $H(s)$ of Eq.~(\ref{eq:anneal}) starts from the
uniform superposition of all spin configurations, and both this state and $H(s)$ are unchanged by flipping every spin and
by translating the torus, so the state never leaves the subspace symmetric under these operations. Levels outside this
subspace can cross the ground level without inducing transitions, so we define $\gmin=\min_s[E_1(s)-E_0(s)]$, with
$E_0(s)$ and $E_1(s)$ the two lowest levels of $H(s)$ in the symmetric subspace. In the trap, this minimum sits at the
avoided crossing near $s_c$, where the lowest one-loop level hands the ground state over to the striped optimum, and a
sweep of duration $T$ ends in the optimum only when $T$ is long compared with $1/\gmin^2$. With logical layers, applied every $\tau$ with angle $\theta=\kappa(s)\tau$, each interval $\tau$ acts like a
continuous term $-\kappa(s)\sum_SX_S$,
\begin{equation}
 e^{-iH(s)\tau}\,e^{i\kappa(s)\tau\sum_SX_S}=e^{-i\left[H(s)-\kappa(s)\sum_SX_S\right]\tau}+O(\tau^2),
 \label{eq:layer_eff}
\end{equation}
so $\gmin$ is taken from the effective Hamiltonian $H(s)-\kappa(s)\sum_SX_S$ (Sec.~\ref{app:methods}).

\begin{figure}[!htb]
\includegraphics{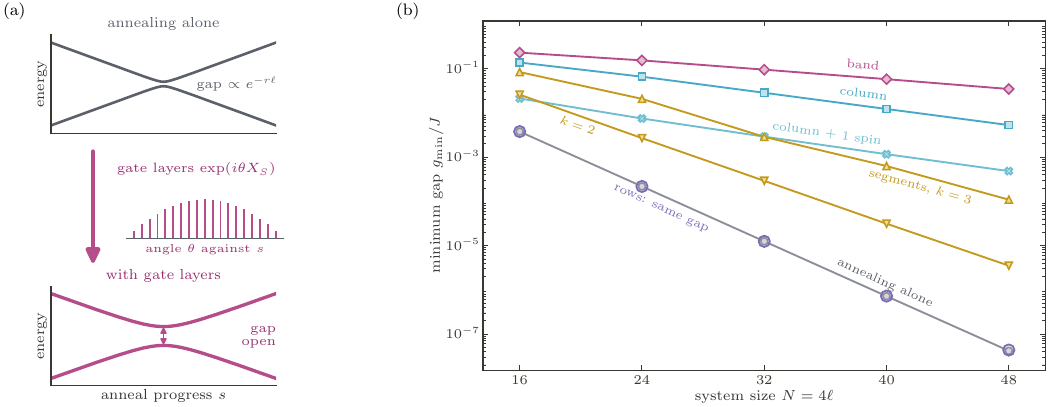}
\caption{\textbf{The minimum gap closes exponentially with the loop length $\ell$, and logical strings keep it open.}
(a) The two lowest levels near the handover. Annealing alone faces a minimum gap closing as $\exp(-r\ell)$, whereas gate
layers $\exp(i\theta X_S)$, with an angle $\theta$ that rises and then falls during the sweep, keep it open. (b) Minimum gap
over the anneal, from exact diagonalization up to $\ell=8$ and from converged DMRG or two-sided eigenvector continuation
beyond (Sec.~\ref{app:methods}). Band strings enlarge it more than any other string family at every $\ell$, whereas row
strings leave it unchanged. The remaining curves show a column with one extra spin and column segments of $k=2$ and $3$ spins.}
\label{fig:gap}
\end{figure}

Three controls show that the strings enlarge the minimum gap because they connect the one-loop sector to the striped
optimum, not because they flip many spins or keep the triangle rule (Fig.~\ref{fig:gap}b). A row string flips a comparable number of spins but winds horizontally, so it leaves $N_D$
unchanged and $\gmin$ virtually unchanged. A column with one neighboring spin added breaks the triangle rule on the
optimum, yet it still winds vertically, connects the two sectors and enlarges the minimum gap by a factor that grows with $\ell$ almost as fast as for a bare column. Column
segments of $k$ spins do not close around the torus, so connecting the two sectors takes several of them, and more the longer the torus, leaving them ever further behind a full column as $\ell$ grows. Only a string that winds vertically connects the two sectors in a single step, at an order that does not
grow with $\ell$.

\section{Implementing a logical layer}
\label{app:implement}

A logical layer applies $\prod_S\exp(i\theta X_S)$ over a family of logical strings, where $X_S=\prod_{j\in S}X_j$ flips
all spins of the string $S$ at once. A column string has $\ell$ qubits $q_1,\dots,q_\ell$ and a band string has $2\ell$.
Products of single-qubit rotations $\exp(i\theta X_{q_j})$ cannot replace the rotation of a string, because they commute
and so amount to a pulsed local transverse field, which couples the sectors only at order $\ell$. We give two circuits for
a logical layer. The parity-check circuit treats a string as one object and takes two multiqubit gates for any string
length. Column folding uses only nearest-neighbor two-qubit gates, which neutral-atom processors already perform with high
fidelity.

\begin{figure}[!htb]
\includegraphics{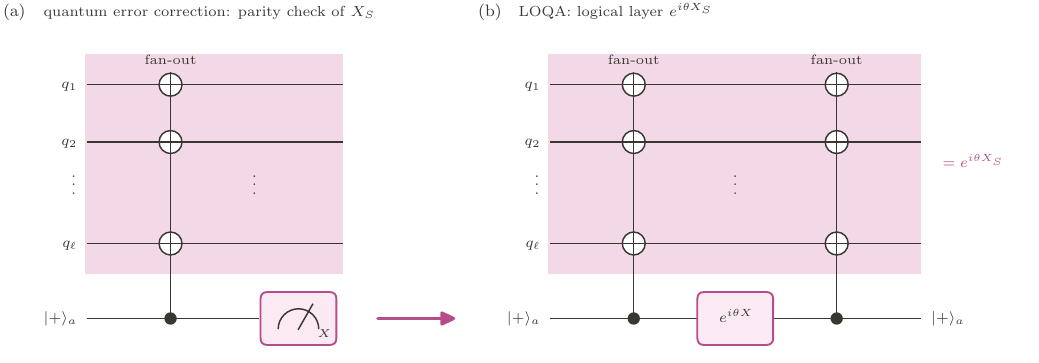}
\caption{\textbf{A logical layer is an error-correction parity check with its readout replaced by a rotation.} (a) An
ancilla $a$ prepared in $|{+}\rangle_a$ copies $X_S=X_{q_1}\cdots X_{q_\ell}$ of the string qubits $q_1,\dots,q_\ell$
(shaded) through a fan-out of controlled-NOT gates and is read out in the $X$ basis. (b) Rotating the ancilla instead and
repeating the fan-out applies $e^{i\theta X_S}$ and returns the ancilla to $|{+}\rangle_a$, with two fan-outs for any
string length $\ell$.}
\label{fig:parity}
\end{figure}

\emph{Parity-check circuit.} The rotation of a whole string is the parity-check circuit of quantum error correction with its readout replaced by a rotation (Fig.~\ref{fig:parity}).
To measure $X_S$, quantum error correction adds an ancilla qubit $a$ prepared in $|{+}\rangle_a$, the eigenstate of $X_a$
with eigenvalue $+1$. A controlled-NOT gate with control $a$ and target $q_j$ flips $q_j$ whenever $a$ is in $|1\rangle$,
and a fan-out $U$ applies this gate from $a$ to each of $q_1,\dots,q_\ell$ in turn. Because the ancilla starts in the
superposition $(|0\rangle_a+|1\rangle_a)/\sqrt2$, the fan-out flips the whole string, that is applies $X_S$, only in the
$|1\rangle_a$ branch. If the string is in an eigenstate $|\psi_x\rangle$ of $X_S$,
with $X_S|\psi_x\rangle=x|\psi_x\rangle$ and $x=+1$ or $-1$, this flip leaves the string unchanged and only multiplies the
$|1\rangle_a$ branch by $x$. The ancilla thus ends in $(|0\rangle_a+x|1\rangle_a)/\sqrt2$, which is $|{+}\rangle_a$ for
$x=+1$ and $|{-}\rangle_a$ for $x=-1$, and reading it out in the $X$ basis gives $x$~\cite{fowler2012,bluvstein2024}. Rotating the ancilla by $\exp(i\theta X_a)$ instead of reading it out multiplies this state by the phase
$e^{i\theta x}$, because $(|0\rangle_a+x|1\rangle_a)/\sqrt2$ is the eigenstate of $X_a$ with eigenvalue $x$. A second
fan-out then multiplies the $|1\rangle_a$ branch by $x$ once more and, since $x^2=1$, returns the ancilla to
$|{+}\rangle_a$. Ancilla and string are thus back in their initial state $|{+}\rangle_a|\psi_x\rangle$, except for the
phase $e^{i\theta x}$ that the rotation left on the whole state, so the layer maps $|\psi_x\rangle$ to
$e^{i\theta x}|\psi_x\rangle$. This is exactly what $\exp(i\theta X_S)$ does to the eigenstate, since
$\exp(i\theta X_S)|\psi_x\rangle=e^{i\theta x}|\psi_x\rangle$. Any state $|\psi\rangle$ of the string is a superposition
of eigenstates with $x=+1$ and $x=-1$, and each part picks up its own phase, so the layer acts on $|\psi\rangle$ as
$\exp(i\theta X_S)$ and returns the ancilla to $|{+}\rangle_a$,
\begin{equation}
 U e^{i\theta X_a}U\,|{+}\rangle_a|\psi\rangle=|{+}\rangle_a\,e^{i\theta X_S}|\psi\rangle ,
 \label{eq:fanout}
\end{equation}
where $U$ denotes the fan-out. Two fan-outs around a rotation of the ancilla thus implement the string rotation
$\exp(i\theta X_S)$ of a logical layer, and the circuit with which a quantum memory checks a parity becomes the layer that
moves the annealer between sectors. It costs two fan-outs for any $\ell$, and a proposed Rydberg protocol performs each fan-out as a single multiqubit
gate~\cite{khazali2020}. Trapped ions obtain the same rotation without an ancilla, from two global M{\o}lmer--S{\o}rensen
pulses on the string around a rotation of one of its ions~\cite{muller2011}.

\begin{figure}[!htb]
\centering
\includegraphics{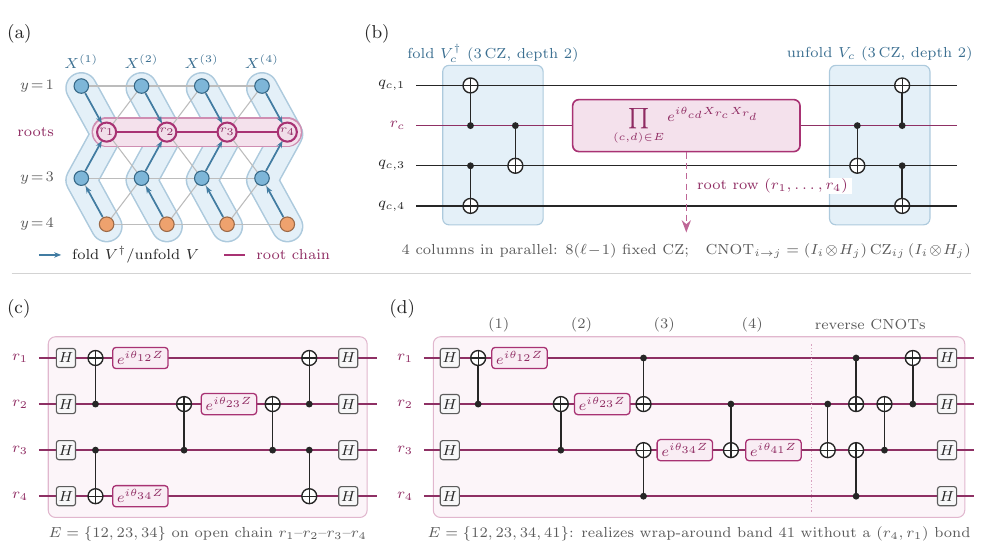}
\caption{\textbf{Compilation of a logical layer into nearest-neighbor two-qubit gates.} (a) On the $4\times4$ array, the
four column operators $X^{(1)},\dots,X^{(4)}$ (blue) are folded in parallel onto four root qubits $r_1,\dots,r_4$
(magenta), and the band rotations act on the roots before the columns are unfolded. (b) Fold $V_c^\dagger$ and unfold $V_c$
of one column, with three CZ gates each. (c) Circuit on the roots for the three bands of an array with open boundaries,
with $6$ CZ gates. (d) Circuit on the roots for the four bands of the torus, with $10$ CZ gates and no gate between $r_4$
and $r_1$.}
\label{fig:folding}
\end{figure}

\emph{Column folding.} A layer can also be compiled into controlled-$Z$ (CZ) gates between neighboring qubits, without an
ancilla (Fig.~\ref{fig:folding}). Every band string is the product of two column operators
$X^{(c)}=\prod_{y=1}^{\ell}X_{c,y}$, where $c=1,\dots,L_x$ labels the column. In each column we choose one qubit near the
middle as the root $r_c$. A tree $V_c$ of $\ell-1$ controlled-NOT gates between neighbors, each one CZ gate between two
Hadamard gates, spreads a flip of the root over the whole column,
\begin{equation}
 V_cX_{r_c}V_c^\dagger=X^{(c)} .
 \label{eq:coltree}
\end{equation}
Applying $V_c^\dagger$ therefore folds the parity of the column onto its root, as the fan-out folds it onto the ancilla in
the parity-check circuit. Different columns share no qubit, so all of them fold in parallel, with $V=\prod_cV_c$, and the
band strings then act only on the row of roots,
\begin{equation}
 \prod_{(c,d)}e^{i\theta X^{(c)}X^{(d)}}=V\Big[\prod_{(c,d)}e^{i\theta X_{r_c}X_{r_d}}\Big]V^\dagger ,
 \label{eq:colfold}
\end{equation}
where $(c,d)$ runs over the pairs of adjacent columns that form the bands. Because one fold and one unfold serve all bands
of a layer, the cost is far below that of compiling each band separately. On four columns, folding and unfolding take
$8(\ell-1)$ CZ gates. The four bands of the periodic torus add $10$ CZ gates on the chain of roots, which needs no bond
between the first and the last root (Fig.~\ref{fig:folding}d), so a layer takes $8\ell+2$ CZ gates instead of
$16\ell-8$. With open boundaries only three bands remain, and a layer takes $8\ell-2$ (Fig.~\ref{fig:folding}c).

The global spin flip lowers this cost further on the torus. The sweep starts from the uniform superposition, and both
$H(s)$ and the layers commute with $\prod_iX_i$, so the state keeps the eigenvalue $\prod_iX_i=1$ throughout. A band and
the band formed by the other two columns multiply to $\prod_iX_i$, and they therefore act identically on the state. Two of
the four bands with twice the angle reproduce the whole layer exactly, and folding the three columns that they cover takes
$6\ell-2$ CZ gates per layer.

\emph{Cost of a run.} Table~\ref{tab:layercost} compares the two circuits. The parity-check circuit takes the same number
of gates at every size, which is the count used in Fig.~\ref{fig:qaoa}, and column folding takes a number that grows
linearly with $\ell$. A shorter window compensates for this growth. With $45$ layers whose angles are optimized on the
$4\times4$ torus and then kept fixed, the success probability at $T=500$ is $0.89$, $0.72$ and $0.33$ at $N=16$, $24$ and
$32$, no lower than with the $125$ layers of Fig.~\ref{fig:qaoa} at $N=24$ and $32$ and close to it at $N=16$, and a run
takes $990$, $1530$ and $2070$ CZ gates. Runs compiled entirely into two-qubit gates thus stay near $10^3$ entangling gates,
still more than eight orders of magnitude below the QAOA optimization. CZ gates with $99.85\%$ fidelity have been
demonstrated~\cite{evered2026high}. At that error rate the decay $e^{-0.8\,\epsilon N_g}$ of Sec.~\ref{app:methods} leaves
about $0.3$ of the success probability at $N=16$, still more than two orders of magnitude above annealing alone.

\begin{table}[!htb]
\caption{Entangling gates of the two circuits for the band strings on $4\times\ell$ tori. A run has $125$ layers in
Fig.~\ref{fig:qaoa} and $45$ in the shorter window.}
\label{tab:layercost}
\begin{ruledtabular}
\begin{tabular}{lcccc}
Circuit & Gate & Per layer & $125$ layers, $N=16$ to $40$ & $45$ layers, $N=16$ to $40$\\
\hline
Parity check, four bands & fan-out & $8$ & $1000$ & $360$\\
Column folding, four bands & CZ & $8\ell+2$ & $4250$ to $10250$ & $1530$ to $3690$\\
Column folding, two bands with doubled angle & CZ & $6\ell-2$ & $2750$ to $7250$ & $990$ to $2610$
\end{tabular}
\end{ruledtabular}
\end{table}

\emph{Pausing the sweep.} In a Rydberg-atom array the sweep of Eq.~\eqref{eq:ryd} uses the ground state $|g\rangle$ and
the Rydberg state $|r\rangle$, whose interactions are always on, whereas gates act on two long-lived hyperfine states. Before
each layer the drive is therefore switched off and a fast global pulse transfers $|r\rangle$ to a hyperfine state, which
freezes the interactions, and a second pulse restores $|r\rangle$ after the layer. The transfer must be fast compared with
$1/V_{\rm NN}$. All sweep times $T$ in this work count only the analog evolution between the layers, so the pauses lengthen
the experiment but not $T$.

\emph{Faster layers.} Coupling all qubits of a string to one shared bosonic mode would rotate the string in a time
independent of its length. Trapped ions do so through their motion~\cite{muller2011}, and for neutral atoms an optical cavity
can play this role through a geometric phase gate~\cite{brennen2009}. Cavity-coupled atom arrays are
advancing quickly~\cite{deist2022,ye2026}, and with stronger atom--cavity coupling this route would make the cost of a layer
independent of $\ell$ again, now without an ancilla.

\FloatBarrier

\section{Logical strings for general constraints}
\label{app:general}

\begin{figure}[!htb]
\includegraphics[width=\textwidth]{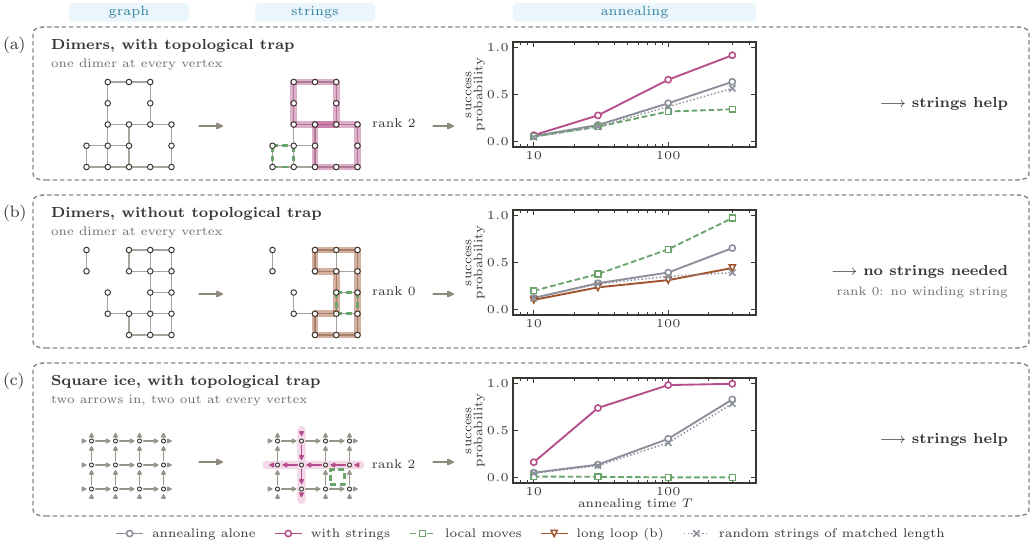}
\caption{\textbf{Logical strings found from the constraint graph let the sweep escape the topological trap, and without a trap local moves suffice.} Each panel shows the conservation law, its constraint graph (vertices for constraints, edges for variables), the strings found from the graph (shaded, with the rank of the sector group), one local move (green dashed) and the success
probability against sweep time
$T$. (a) Dimers on a $5\times5$ grid with seven vertices removed, leaving two holes enclosed by the remaining grid. Strings around the holes raise the success probability, whereas local-move layers and random strings of the same length do not help. (b) Dimers on a $5\times5$ grid with seven vertices removed, all connected to the boundary, so no hole is enclosed. The sector group is then trivial, so there is no trap and no string to add, and local-move layers raise the success probability, whereas layers of the longest loop (orange, $14$ edges), which encloses no hole, do not help. (c) Square ice
on a $4\times3$ torus. Arrow-flip strings bring the success probability close to one, whereas local-move layers drive it nearly to zero and random strings of the same length do not help.}
\label{fig:sector}
\end{figure}

Logical strings can be built not only for the triangular Ising model but for any optimization problem whose hard constraints are local conservation laws, such as perfect matchings, network flows, the ice rule and the Gauss law of
lattice gauge theories~\cite{moessner2000,rokhsar1988,moessner,yan2023}. In all of them the feasible configurations
split into sectors that local moves cannot connect, and the strings that connect the sectors follow from the
constraints alone, before the optimum is known.

Consider a constraint graph with one vertex per constraint and one edge per variable, and integer edge variables $x_e$, which together form the configuration vector $x=(x_e)$, obeying a local conservation law at every vertex $v$,
\begin{equation}
 \sum_{e\ni v}\sigma_{v,e}\,x_e=b_v ,
 \label{eq:conservation}
\end{equation}
with signs $\sigma_{v,e}=\pm1$ and vertex targets $b_v$. For a perfect matching $x_e\in\{0,1\}$ marks the dimers, all
signs are $+1$ and $b_v=1$, and for a flow $x_e$ is the current on edge $e$ and $b_v$ the net inflow at $v$. Two
feasible configurations $x$ and $x'$ obey the same targets, so their difference $c=x'-x$ obeys
\begin{equation}
 \sum_{e\ni v}\sigma_{v,e}\,c_e=0
 \label{eq:circulation}
\end{equation}
at every vertex. Such a $c$ is a \emph{circulation}, a combination of closed loops of changed variables, and the closed loops of a
connected graph with $E$ edges and $V$ vertices span a space of dimension $E-V+1$, one dimension per independent
loop. A local move changes a feasible configuration only on the few edges of one short loop. For dimers it is the
plaquette flip, which takes the two parallel dimers of one square away and places the other two. We write $m_k$ for the change made by the $k$-th local move, $k=1,\dots,K$,
a vector with one entry per edge, so the move takes a configuration $x$ to $x+m_k$. Each $m_k$ sums to zero at every vertex and is
itself a circulation. Local moves can build every sum $\sum_k n_k m_k$ with integer $n_k$, but not necessarily every
circulation, that is, every vector $c$ with one integer entry per edge that obeys Eq.~\eqref{eq:circulation}. The
sector group measures what they cannot build, the set of all circulations modulo those built from local moves,
\begin{equation}
 \mathcal S=\frac{\{c\in\mathbb Z^{E}:\ c \text{ obeys Eq.~\eqref{eq:circulation}}\}}{\{\textstyle\sum_k n_k m_k:\ n_k\in\mathbb Z\}} ,
\end{equation}
which counts two circulations as the same when local moves turn one into the other. The elements of $\mathcal S$ are these classes, each holding the circulations that local moves turn into one
another. Each configuration $x$ carries one element of $\mathcal S$, the class $[x-x_0]$ of its difference from a fixed
reference configuration $x_0$. A local move leaves this element unchanged because it adds one of the $m_k$. Configurations that local moves
connect therefore carry the same element, and two configurations with different elements lie in different sectors,
which no sequence of local moves can join. Although each element of $\mathcal S$ is a whole class of circulations, classes can be added like the circulations
they hold, and every class is an integer combination of a few independent ones, just as every point of a lattice is
reached by integer steps along a few axes. On a torus, for instance, a class is fixed by two winding numbers, one per
periodic direction, and $\mathcal S$ has infinitely many elements but two independent directions. The rank of
$\mathcal S$ counts these independent directions, which are the independent loops that local moves cannot build,
\begin{equation}
 R=(E-V+1)-\operatorname{rank}M ,
 \label{eq:rank}
\end{equation}
where $M$ is the matrix whose rows are the local moves $m_k$. Here $E-V+1$ counts all independent loops of the graph and $\operatorname{rank}M$ counts those that local moves
can build, so their difference counts the independent loops that local moves cannot build, which is the rank of
$\mathcal S$. For example, on an $L\times L$ square torus with the $L^2$ face boundaries as local moves, these
boundaries sum to zero, so $\operatorname{rank}M=L^2-1$ and $R=(L^2+1)-(L^2-1)=2$, the two loops that wind around the
torus. In general the loops that local moves cannot build wind around a hole or a periodic direction of the graph, so the group is set by the holes and periodic directions of the constraint graph and not by
the cost. The rank and the class of every configuration thus follow from linear algebra on $M$, without enumerating
feasible configurations.

\begin{table}[!htb]
\caption{\textbf{Only constrained problems with a nonzero rank can trap an anneal.} For each of fourteen instances
from four problem families, the rank $R$ follows from Eq.~\eqref{eq:rank} and the sectors from exhaustive enumeration
of the feasible configurations. Assignment on $K_{n,n}$ pairs each of $n$ workers with one of $n$ jobs, with every
worker allowed to take every job. Here triangular dimers are dimers on the triangular lattice, not the dual honeycomb dimers of the main text. Local moves are alternating cycles of length at most $4$ (square and triangular dimers, assignment) or $6$ (honeycomb), and cycles of length at most $4$ for flows.}
\label{tab:census}
\small
\begin{tabular}{lrrcc}
\toprule
Problem and graph & configurations & sectors & rank $R$ & topological trap possible\\
\midrule
assignment, $K_{5,5}$ & 120 & 1 & 0 & no\\
assignment, $K_{6,6}$ & 720 & 1 & 0 & no\\
dimers, square $6\times6$ open & 6\,728 & 1 & 0 & no\\
dimers, square $4\times4$ torus & 272 & 1 & 0 & no\\
dimers, triangular $4\times4$ torus & 1\,920 & 1 & 0 & no\\
$\mathbb Z_2$ flow, $4\times4$ torus & 131\,072 & 1 & 0 & no\\
integer flow, $4\times4$ open & 2\,053 & 1 & 0 & no\\
\midrule
dimers, square $6\times6$ open, one $2\times2$ hole & 1\,444 & 3 & 1 & yes\\
dimers, square $6\times6$ torus & 90\,176 & 25 & 2 & yes\\
dimers, honeycomb $8\times4$ torus & 449 & 13 & 2 & yes\\
dimers, honeycomb $8\times8$ torus & 84\,609 & 25 & 2 & yes\\
$\mathbb Z_2$ flow, $5\times5$ open, one hole & 8\,192 & 2 & 1 & yes\\
integer flow, $4\times4$ open, one hole & 171 & 3 & 1 & yes\\
integer flow, $5\times5$ open, one hole & 52\,357 & 5 & 1 & yes\\
\bottomrule
\end{tabular}
\end{table}

The rank tells which problems can trap an anneal (Table~\ref{tab:census}). Whenever local moves can build every loop of the constraint graph, $R=0$ and the problem has a single sector, as for example in assignment problems, which pair each of $n$ workers with one of $n$ jobs, in dimer
coverings and network flows on a rectangular grid with open boundaries and no holes, and in dimer coverings on a torus so
small that a winding loop is no longer than a local move. In all of them the feasible configurations form a single sector, and no topological trap can form. Dimer coverings and network flows on a grid with a hole, or on a torus large enough that a winding loop is
longer than every local move, have $R>0$ and several sectors, $25$ for square dimers on a $6\times6$ torus, between
which only strings move. The rank, computed from the constraint graph without enumerating configurations, thus flags the problems in which
a topological trap is possible, those with $R>0$, where it forms once quantum fluctuations
favor a sector other than that of the optimum.

When $R>0$, the logical strings come from the generators of $\mathcal S$, but only some of them are needed, those
that connect the sector holding the sweep to the sector of the optimum. Quantum fluctuations tend to hold the sweep
in the sector richest in local moves, which Eq.~\eqref{eq:eff} identifies. The optimum usually lies in the sector with
the lowest typical energy, which averages of the couplings along the loops locate. The escape strings, the logical
strings that let the sweep leave the trap, are then the shortest loops representing the generators that separate
these two sectors. On the triangular torus this recipe gives a rank-two group generated by column and row windings.
Only the column windings connect the one-loop sector to the striped optimum, so the recipe recovers the column
strings of Fig.~\ref{fig:strings}a, while row strings leave the minimum gap virtually unchanged
(Fig.~\ref{fig:gap}b).

When a trap does form, as on square ice and on a dimer grid with holes, the escape strings let the sweep escape it (Fig.~\ref{fig:sector}a,c). On square ice with one qubit per edge and a vertex-rule penalty, whose
rank-two group is generated by row and column fluxes, arrow-flip strings bring the success probability close to one,
whereas local-move layers drive it nearly to zero (Fig.~\ref{fig:sector}c). On a dimer grid whose removed vertices
enclose holes, strings around the holes raise the success probability while local-move layers and random strings of
the same length do not help (Fig.~\ref{fig:sector}a). When the removed vertices enclose no hole, the group is trivial,
so there is no trap and no string to add, and local-move layers help instead, whereas layers of the longest loop,
which encloses no hole, do not help (Fig.~\ref{fig:sector}b). Local moves thus deepen the trap when sectors exist and
help when they do not, and only strings cross between sectors. For optimization problems whose hard constraints are local conservation laws, the constraint graph can thus
indicate, before an anneal, whether a topological trap may form and which logical strings can let the sweep escape
it.

Figure~\ref{fig:universality} in the End Matter applies the same construction to the seven problems described in
its caption. Each instance has $20$ to $24$ qubits and is evolved exactly as a state vector, with $\Gamma=2$,
$\kappa_0=0.3$, penalty $\mu=2$ and a string layer every $\tau=0.1$, the same for all seven. Random strings act on as
many qubit sets as the logical strings, of the same lengths, drawn at random and redrawn whenever one maps a feasible
configuration to another, and the figure shows the mean and range of three draws.

\FloatBarrier
\section{Rydberg arrays with open boundaries}
\label{app:open}

\begin{figure}[!htb]
\includegraphics{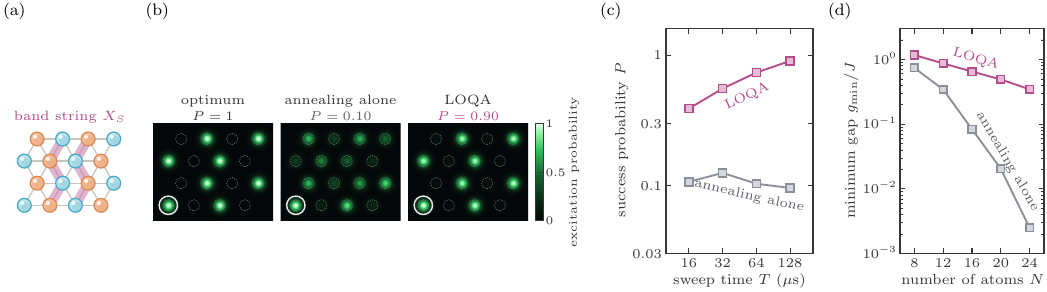}
\caption{\textbf{The trap persists with open boundaries, and logical strings still let the sweep escape it.} (a)
Triangular $4\times4$ array with open boundaries in the optimum, with a band string $X_S$ running from boundary
to boundary (shaded). (b) Excitation probability of each
atom given that the ringed atom is excited, for the optimum, annealing alone and LOQA at $T=128\,\mu$s, with the
success probability $P$ above each panel. (c) Success probability $P$ against sweep time
$T$, which stays near $0.1$ for annealing alone and rises with slower sweeps for LOQA. (d) Minimum gap $\gmin$ against
the number of atoms $N$, which closes rapidly for annealing alone, whereas band strings keep it open.}
\label{fig:open}
\end{figure}

Real Rydberg arrays have open boundaries, so we repeat the protocol of Fig.~\ref{fig:rydberg} on triangular arrays
with open boundaries and the same sweep, with the detuning of each atom chosen so that the sweep again ends in the
triangular Ising model of Eq.~\eqref{eq:hp} (Sec.~\ref{app:methods}). The minimum gap
of annealing alone still falls rapidly with size, from $0.084J$ at $16$ atoms to $0.0025J$ at $24$
(Fig.~\ref{fig:open}d), and the success probability of annealing alone does not grow as the sweep slows but stays near $0.1$ from
$T=16$ to $128\,\mu$s,
whereas band strings that run from boundary to boundary keep the minimum gap open and raise the success probability to
$0.90$ at $T=128\,\mu$s (Fig.~\ref{fig:open}b--d).

To see why the trap survives, we view the open array as the torus cut open. Cutting removes only the couplings across
the cuts, a boundary term that acts on the atoms next to the boundary, so away from the boundary the triangle rule
and the defect lines are the same as on the torus. The boundary term does one new thing, letting a defect line end on
the boundary, so the number of defect lines is no longer strictly conserved. It does not, however, make this number
easy to change. As on the torus, removing a defect line means flipping a whole column of spins one at a time, and
every flip away from the boundary still breaks the triangle rule, so the one-loop and striped configurations are
coupled only at an order that grows with the number of rows, and the minimum gap still falls rapidly with size. The
sectors of the torus thus survive as approximate sectors, and the trap as an approximate topological trap. The sweep
escapes it in the same way as on the torus, through the torus string cut open at the boundary, a band string running
from boundary to boundary. We expect the same for other constrained problems whose open version differs from a
periodic one by a boundary term, where the sectors of the periodic problem remain approximate sectors and its logical
strings, cut open at the boundary, still let the sweep escape.

\FloatBarrier
\section{Numerical details}
\label{app:methods}

\emph{Model.} The triangular Ising model uses horizontal coupling $J_x=0.9$, diagonal coupling $J=1$ (energy unit) and
transverse field $\Gamma=2$. We set $\hbar=1$ and take $J$ as the energy unit, so times are measured in units of $1/J$. Neighboring rows are offset by half a lattice spacing, alternately to the right and to the
left, so the torus closes vertically without a shift for even $L_y$. Feasible configurations, those obeying the triangle rule, are listed by building the lattice one row at a time and
keeping only rows allowed by the row below, and every row has the same number $N_D$ of antiparallel horizontal
pairs. The first-order model of the main text restricts $H(s)$ and the string terms to this feasible subspace.

\emph{Minimum gap.} Because the uniform initial state and $H(s)$ are invariant under global spin flip and torus
translations, dynamics stay in the symmetric subspace, where $\gmin=\min_s[E_1(s)-E_0(s)]$. With layers, the
gap is that of the effective Hamiltonian $H(s)-\kappa(s)\sum_SX_S$, which a layer of angle $\kappa\tau$ every $\tau$ reproduces to first order in $\tau$, as Eq.~\eqref{eq:layer_eff} shows.

Up to $32$ spins, $E_0(s)$ and $E_1(s)$ are found exactly by iterative sparse eigensolvers (Lanczos or block
Davidson) on a $0.01$ grid in $s$ refined near the minimum, and decay rates $r$ are fitted to these exact points.

Longer tori use DMRG, with the spins ordered column by column, at a trial point $s^*$ near the avoided crossing. DMRG
optimizes several low-lying symmetric levels at $s^*$, and projecting $H(s)$ onto these few states then gives the gap at
nearby values of $s$ without a new optimization. Fitting the two-level form $g(s)^2=\gmin^2+v^2(s-s_c)^2$ of an avoided
crossing at $s_c$ moves $s^*$ to the fitted minimum, and the procedure is repeated until $s^*$ converges.

Where multi-level DMRG fails to converge, we apply two-sided eigenvector continuation~\cite{frame2018,brehmer2023}.
This method builds a small basis from states that are easy to compute and diagonalizes $H(s)$ within it. Away from
the crossing the ground state lies clearly in one sector, so single-level DMRG finds it readily. We compute it at three
values of $s$ on each side of the crossing, starting from the one-loop sector before the crossing and from the striped
sector after it, and these six states contain both levels that meet at the crossing. Diagonalizing $H(s)$ in this
six-dimensional basis then gives the two lowest levels through the crossing and the coupling between the sectors that
sets their gap.
With the minimum over $s$ located on a grid refined down to the width of the avoided crossing, the continuation reproduces the exact
$\ell=8$ gap within $0.03\%$ and multi-level DMRG at $\ell=10$ within $0.7\%$.

A minimum gap from DMRG is shown only when it changes by less than $5\%$ as the bond dimension is raised by at least $30\%$.

\emph{Layers.} At $t_n=n\tau$, a layer applies $\exp(i\theta_nX_S)$ for each string $S$ of a family of strings related by translation, such as all $L_x$ columns, with $\theta_n=\kappa(t_n/T)\,\tau$ and $\kappa(s)=4\kappa_0s(1-s)$ ($\kappa_0=0.3$). When other string families are compared, each string carries a coefficient that multiplies its angle, and the
coefficients of every family sum to $L_x$, as for the $L_x$ column strings with coefficient one each, so that every
family turns by the same total angle per layer.

\emph{Success probability.} $P$ is the final probability of measuring the optimum or its global spin flip.

Up to $32$ spins, the exact state vector is evolved in the subspace symmetric under the global spin flip, with a
second-order Trotter step of $0.05$
($0.02$ for Fig.~2b) and one layer every $\tau=0.2$ in time. Applying a layer every $0.02$ instead shifts $P$ by $1.3\times10^{-3}$ at
$T=300$.

At $N=40$, matrix product states of bond dimension $256$, with the spins ordered row by row, are evolved
with the two-site time-dependent variational principle, the standard way to evolve such states, in steps of $0.2$
($0.1$ for windowed layers), and each string layer is applied exactly before the state is compressed back to this bond
dimension. The same protocol at $N=32$ overestimates the exact success probability by $5\%$ ($0.01\%$ windowed).

\emph{Baselines.} Two-body $XX$ catalysts use $\kappa(s)$ with $\kappa_0=0.3$ (non-stoquastic) or $1$ (stoquastic).
The gap-adapted schedule sets $ds/dt\propto g(s)^2$ from a two-level fit to the exact gap.

QAOA alternates $e^{-i\gamma_kH_P}$ and $e^{i\beta_k\sum_iX_i}$, appending $\prod_Se^{i\alpha_kX_S}$ for band-string
mixers, with angles minimizing $\langle H_P\rangle$ via exact gradients. Up to $24$ spins, the number of layers is increased incrementally to $p=48$ from linear ramps and interpolated shallower
solutions, so each depth starts from linear ramps of the angles and from the previous optimum stretched to the new
number of layers. At $32$ spins, the $24$-spin $p=48$ angles are refined via four Fourier modes per schedule, that is with each angle
schedule written as a sum of four Fourier modes, until the energy converges within $10^{-4}$.

The gate count $N_g$ counts each $R_{ZZ}$ as one entangling gate, any string rotation $\exp(i\theta X_S)$ as two and single-qubit gates as zero, reflecting two single-step
Rydberg fan-out gates around an ancilla rotation (proposed with errors $<1\%$ up to $20$ qubits~\cite{khazali2020}, covering all band
strings). Section~\ref{app:implement} gives the count in two-qubit gates. A single gate error inside a layer usually spoils the run, and simulations with random Pauli errors show that the
success probability falls with $N_g$ and the error rate $\epsilon$ per gate as $e^{-0.8\,\epsilon N_g}$. About $10^3$
gates at $\epsilon=10^{-3}$ therefore keep roughly half of it, the budget marked in Fig.~\ref{fig:qaoa}c. LOQA counts only its string gates ($2500$ full-sweep layers, or $125$
$\sin^2$-windowed layers over $0.825\le s\le0.875$ taking $10^3$ gates at all sizes). QAOA sums all optimization circuits, with each gradient measured by the parameter-shift rule (two circuits per angle)
and $10^3$ shots per evaluation, including the $24$-spin pre-optimization at $N=32$
and the $32$-spin one at $N=40$.

Single-layer QAOA beyond $24$ spins is evaluated exactly via transfer matrices of dimension $16$ (amplitudes) and
$16^2$ (energy), which add the lattice one row at a time.

At $N=40$, $48$-layer QAOA runs on the exact state vector in the subspace symmetric under translations and the global
spin flip ($220$\,GB in single precision), with the field and string gates applied in groups that commute with these
symmetries so that the state stays in this subspace. It reproduces the $N=32$ results and the single-layer
transfer-matrix results within $6\times10^{-6}$. The $N=40$ angles start from the $32$-spin optimum and are refined by minimizing the energy at $N=40$ ($25$ and $31$
evaluations), and we report the highest success probability reached along this refinement, $2.3\times10^{-3}$ with the
standard mixer and $0.34$ with band strings. Choosing angles by success probability requires knowing the optimum, so
this choice favors the baselines.

\emph{Square ice and dimer models.} Square ice places an arrow on every edge of the square lattice, stored in one qubit
as $\sigma_e=+1$ when it points along $+x$ or $+y$ and $\sigma_e=-1$ otherwise, and its ice rule requires two arrows into
and two out of every vertex. The penalty $\mu(Q_v/2)^2$ with $\mu=2$, where $Q_v$ counts the arrows pointing into
vertex $v$ minus those pointing out, enforces this rule, and the cost $-\lambda\sum_{e\in{\rm horizontal}}\sigma_e$ with
$\lambda=0.05$ favors arrows along $+x$. Dimer grids with removed vertices use one qubit
$x_e\in\{0,1\}$ per edge, equal to one when the edge holds a dimer. The penalty $\mu(d_v-1)^2$ with $\mu=2$, where
$d_v$ counts the dimers touching vertex $v$, enforces one dimer at every vertex, and the cost is $-1$ per horizontal
dimer plus a random cost $0.1u_e$ with $u_e\in[0,1]$ on every edge.

\emph{Rydberg array.} $^{87}$Rb atoms on the triangular torus repel with $V_{\rm NN}=2\pi\times4.0$~MHz between
nearest neighbors, and each pair interacts at its shortest distance on the torus. At the detuning
$\Delta_{1/2}=\sum_jV_{ij}/2$, half of the atoms are excited, and $n_i=(1+Z_i)/2$ maps Eq.~\eqref{eq:ryd} onto
Eq.~\eqref{eq:hp} with $J=V_{\rm NN}/4$, the energy unit of Fig.~\ref{fig:rydberg}d, and $J_x=J$, up to weaker couplings $V_{ij}/4$ between farther atoms, which act like the anisotropy $J_x<J$ of Eq.~\eqref{eq:hp}. The sweep raises $\Omega$ to
$\Omega_{\max}=2\pi\times4$~MHz, sweeps $\Delta$ from $-\Delta_{1/2}$ to $\Delta_{1/2}$ and then lowers $\Omega$ to zero,
and it spends the second half of its time on the last stretch of this ramp, after $\Omega$ has fallen to
$0.2\,\Omega_{\max}$. While $\Omega$ falls, a layer acts at every time step $dt=0.01\,\mu$s with $\theta=\kappa\,dt$,
$\kappa=4J\omega(1-\omega)$ and $\omega=\Omega/\Omega_{\max}$.

\end{document}